\documentclass[conference]{IEEEtran}
\IEEEoverridecommandlockouts

\usepackage{cite}
\usepackage{amsmath,amssymb,amsfonts}
\usepackage{graphicx}
\usepackage{stfloats}
\usepackage{textcomp}
\usepackage{csquotes}
\usepackage{microtype}
\newcommand{\subheading}[1]{\noindent\textbf{#1.}\hspace{0.5em}\ignorespaces
}
\PassOptionsToPackage{hyphens}{url}
\usepackage[hidelinks]{hyperref}
\usepackage[capitalize]{cleveref}
\newtheorem{definition}{Definition}

\def\BibTeX{{\rm B\kern-.05em{\sc i\kern-.025em b}\kern-.08em
    T\kern-.1667em\lower.7ex\hbox{E}\kern-.125emX}}

\begin{document}

\title{Multiscale Localised Hodge Energy Signatures:\\
    Quantifying Topology and Geometry in Networks}

\author{\IEEEauthorblockN{Vincent P.\ Grande\thanks{Funded by the German Research Foundation (DFG) within Research Training Group 2236 (UnRAVeL) and by the European Union (ERC, HIGH-HOPeS, 101039827). Views and opinions expressed are however those of the authors only and do not necessarily reflect those of the European Union or the European Research Council Executive Agency. Neither the European Union nor the granting authority can be held responsible for them.
}}
    \IEEEauthorblockA{\textit{Dept. of Computer Science} \\
    \textit{Center for Computational Life Sciences}\\
        \textit{RWTH Aachen University, Germany}\\
        grande@netsci.rwth-aachen.de}
    \and
    \IEEEauthorblockN{Michael T.\ Schaub}
    \IEEEauthorblockA{\textit{Depts. of Computer Science and Biology} \\
    \textit{Center for Computational Life Sciences}\\
        \textit{RWTH Aachen University, Germany}\\
        schaub@netsci.rwth-aachen.de}
}

\maketitle

\begin{figure*}[b]
    \centering
    \includegraphics[width=\textwidth]{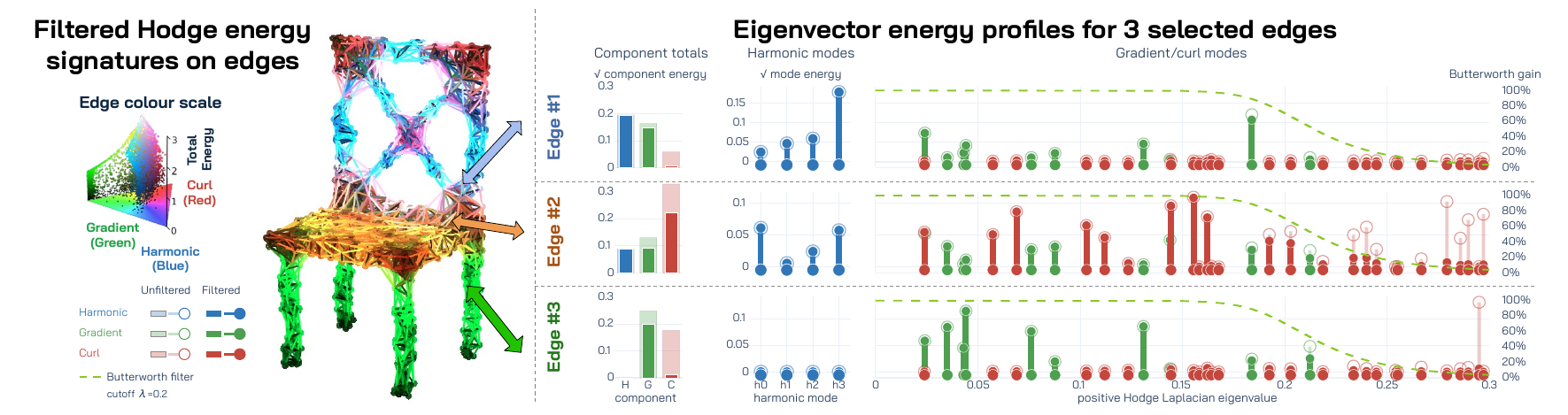}
    \caption{
        \emph{Left:} Our method applied to a simplicial complex on a toy point cloud of a chair.
    Each edge $e$ is assigned a filtered Hodge energy signature $E_{T,\varepsilon}^g(e)$ in~\eqref{eq:hodge_energy}, split into harmonic, gradient, and curl components.
    The colour mixture encodes the local aggregate of these components: harmonic energy (blue) marks loop-like structures in the backrest, gradient energy (green) highlights bridge- or support-like regions such as the legs, and curl energy (red) highlights larger 2D components like the seat and the connected hubs of the backrest.
    \emph{Right:} For three selected edges, indicated by the arrows, the spectral profiles show how the total edge energy decomposes across individual harmonic modes and gradient/curl eigenmodes: pale/open marks indicate unfiltered eigenvector energy; solid marks indicate the energy retained by a Butterworth low-pass filter with cutoff $\lambda_c=0.2$.
    Choosing a different filter cutoff $\lambda_c$ or a different scale parameter $\varepsilon$ would change the relative contributions and localisations of these components, thus encoding different aspects of the underlying geometry and topology.
    The reported total component unfiltered energy is indicative of the low-frequency part with $\lambda < 0.56$.
    }
    \label{fig:fig1}
\end{figure*}

\begin{figure*}[t]
    \centering
    \includegraphics[width=0.9\textwidth]{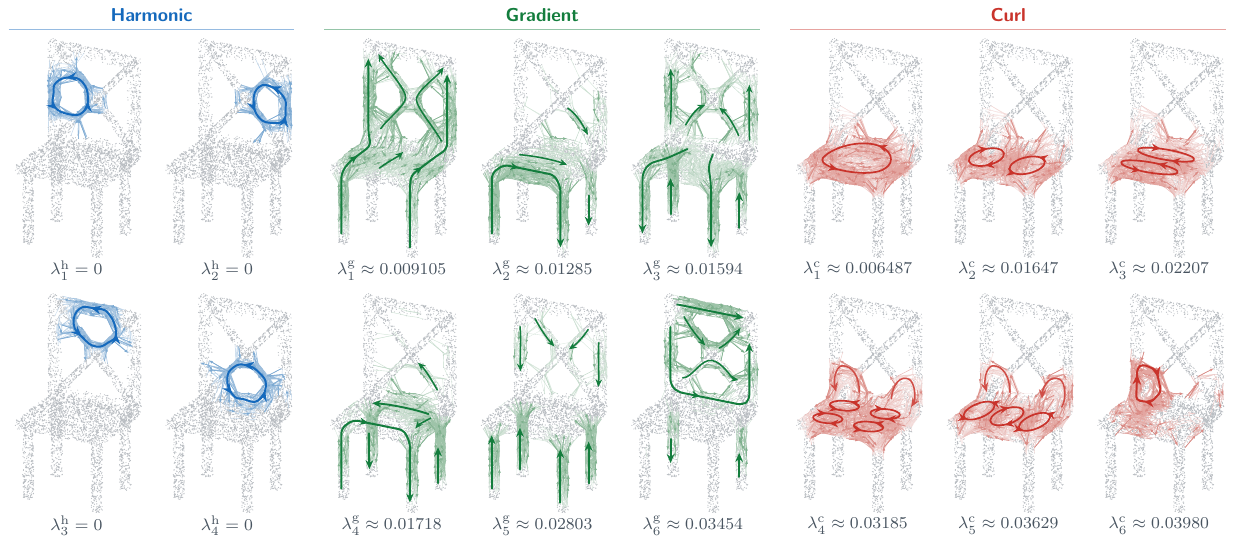}
    \caption{
        \textbf{Sixteen eigenvectors of the unweighted Hodge $1$-Laplacian $L_1$} on an $\alpha$-complex of the chair point cloud ($\beta_1 = 4$), grouped into harmonic ($\lambda_1^{\mathrm{h}}$--$\lambda_4^{\mathrm{h}} = 0$), gradient ($\lambda_1^{\mathrm{g}}$--$\lambda_6^{\mathrm{g}}$), and curl ($\lambda_1^{\mathrm{c}}$--$\lambda_6^{\mathrm{c}}$) subspaces.
        We draw edges whose eigenvector coefficient has absolute value greater than $10\%$ of the largest coefficient magnitude in that eigenvector.
        The four harmonic eigenvectors span $\ker L_1$ around the four closed openings in the backrest, where we have picked a basis separating the four holes.
        Low-eigenvalue gradient eigenvectors in $\operatorname{Im} B_1^\top$ highlight thin, $1$-dimensional bridge and support regions such as the legs, stretchers, and side posts: like the open ring in \cref{fig:hodge-defects}(c), these chains of edges carry flow between distant parts of the chair without shortcut edges to close a cycle, progressing from a global leg-to-backrest current ($\lambda_1^{\mathrm{g}}$) to shorter opposing flows on individual legs and braces ($\lambda_2^{\mathrm{g}}$--$\lambda_6^{\mathrm{g}}$).
        Conversely, curl eigenvectors in $\operatorname{Im} B_2$ live on $2$-dimensional triangulated sheets and dense junctions: $\lambda_1^{\mathrm{c}}$ forms a single broad circulation across the filled seat, analogous to the disk in \cref{fig:hodge-defects}(f), while $\lambda_2^{\mathrm{c}}$--$\lambda_6^{\mathrm{c}}$ split the seat into a different number of counter-rotating cells and localise at the backrest--seat joints.
    }
    \label{fig:holey-chair-eigenvectors}
\end{figure*}

\begin{abstract}
    We introduce multiscale localised Hodge energy signatures, interpretable local descriptors for simplicial complexes and point clouds.
    The method assigns a filtered spectral energy to simplices, decomposed into harmonic, gradient, and curl components, and aggregates these quantities to nodes or points across scales.
    We give an interpretation of gradient and curl eigenvectors as relaxed notions of almost-holes, akin to the Fiedler vector of the graph Laplacian, and show how this motivates our multiscale construction.
    In contrast to single-filter, single-scale constructions, our method builds component-wise signatures from a bank of filters over a family of complexes at multiple scales.
    This extends spectral techniques for graphs to higher-order domains, while providing a topological interpretation via the Hodge decomposition.
    Experiments on a controlled synthetic segmentation benchmark and ShapeNetPart show that our signatures carry meaningful geometric and topological information.
\end{abstract}

\begin{IEEEkeywords}
    topological signal processing, graph signal processing, Hodge Laplacian, simplicial complexes, point clouds
\end{IEEEkeywords}

\section{Introduction}
Many applications in network science, computational biology, medicine, and machine learning require local, quantifiable descriptors of geometric and topological structure.
On graphs and surfaces, spectral methods turn global connectivity into local node or point scores by evaluating or pooling filtered Laplacian eigenmodes~\cite{hammond2011wavelets,sun2009hks}.
When data involve multi-way interactions or sampled geometry beyond pairwise edges, simplicial and cellular complexes model higher-order structure explicitly through edges, triangles, and cells, whose Hodge Laplacians decompose signals orthogonally into gradient, harmonic, and curl subspaces~\cite{lim2020hodge,barbarossa2020tsp,schaub2021signal,hoppe2025cell}.

Turning Hodge Laplacian spectra into stable, multiscale local descriptors on networks and point clouds faces two main challenges.
At a fixed scale, individual Hodge Laplacian eigenvectors capture distinct structural roles~\cite{grande2024disentangling}, yet depend on arbitrary edge orientations and basis rotations inside repeated or clustered eigenspaces.
Across changing connection scales, filtration-based topological methods capture multiscale structure, yet typically output global invariants or spectra for the entire complex~\cite{memoli2022persistent}.
Here we introduce \emph{multiscale localised Hodge energy signatures} (\cref{fig:fig1}), combining a filtration of simplicial complexes with a bank of spectral filters.
At each filtration scale, we sum filtered squared eigenvector entries separately over the harmonic, gradient, and curl subspaces and pool the resulting simplex energies to vertices or points, producing unsupervised, orientation- and basis-invariant local descriptors that retain a direct Hodge-theoretic interpretation.
Just as the Fiedler vector relaxes disconnected graph components, we show that small gradient and curl eigenvectors relax binary hole counting into two complementary types of \enquote{almost-holes}: open loops or thin bridges, and filled loops or 2D sheets.
On synthetic and ShapeNetPart point-cloud segmentation benchmarks, supplying these signatures to a neural network consistently improves segmentation quality, especially when labelled data are scarce.

\subheading{Code}
We make code and Jupyter notebooks illustrating our method available at \url{https://gitlab.git.nrw/rwth-netsci/2026-multiscale-localised-hodge-energy-signatures}.

\subheading{Related Work}
\label{sec:related_work}\ignorespaces
On a single network, our approach builds on spectral descriptors and higher-order filters that turn global Laplacian structure into local scores.
Graph wavelets and the heat kernel signature pool filtered eigenmodes into multiscale node or surface descriptors~\cite{hammond2011wavelets,sun2009hks}, while local densities of states use squared Hodge eigenvector entries on simplices for complex sparsification~\cite{savostianov2025local}.
Similarly, Hodge PageRank evaluates a single localised filter on oriented edges~\cite{schaub2020random}, whereas simplicial filters~\cite{barbarossa2020tsp,yang2022filters} and Hodgelets~\cite{roddenberry2022hodgelets} process observed edge flows.
To localise topology without observed flows, topological point features project onto harmonic representatives of true holes~\cite{grande2025point}.

Across changing connection scales, we build on methods that track Hodge spectra along a filtration to capture geometry beyond persistent homology.
Persistent Laplacians record harmonic dimensions and positive eigenvalues globally without assigning scores back to simplices or points~\cite{memoli2022persistent}.
Following individual small Hodge eigenvectors across scales captures local bridges and sheets~\cite{grande2024disentangling}, yet modes swap order and depend on orientations and eigenspace rotations.
Our signatures combine filter scales with filtration scales, pooling filtered squared eigenvector entries separately within each Hodge subspace into unsupervised, basis-invariant local descriptors.

\section{Understanding Hodge Laplacian Eigenvectors}
\label{sec:understanding_hodge}
Methods from topological data analysis like persistent homology count the exact number of holes.
There, whether a structure is classified as a hole is a binary decision.
On noisy networks and point clouds, however, this distinction is often too strict: a loop is not counted if a single closing edge is missing, and it vanishes as soon as a stray triangle (e.g., due to outliers) fills its interior, even though the surrounding data remain clearly loop- or sheet-like.
In this section, we show how we can view the Hodge Laplacian eigenvectors as relaxations of these binary tests, and how the gradient and curl eigenvectors capture two distinct notions of \enquote{almost-holes}.

\subheading{Simplicial Complexes and the Hodge Laplacian}
Consider a finite simplicial complex $K = (V, E, F)$ of vertices $V$, edges $E$, and filled triangles $F$.
After fixing arbitrary reference orientations on the edges and triangles, vertex, edge, and triangle signals are vectors in $\mathbb{R}^{|V|}$, $\mathbb{R}^{|E|}$, and $\mathbb{R}^{|F|}$ with the standard Euclidean inner product $\langle \cdot, \cdot \rangle$ and norm $\lVert \cdot \rVert$.
An edge vector $u \in \mathbb{R}^{|E|}$ encodes a directed flow whose entry $u(e)$ flips sign when the reference direction of $e$ is reversed.

\begin{figure*}[t]
    \centering
    \includegraphics[width=0.98\textwidth]{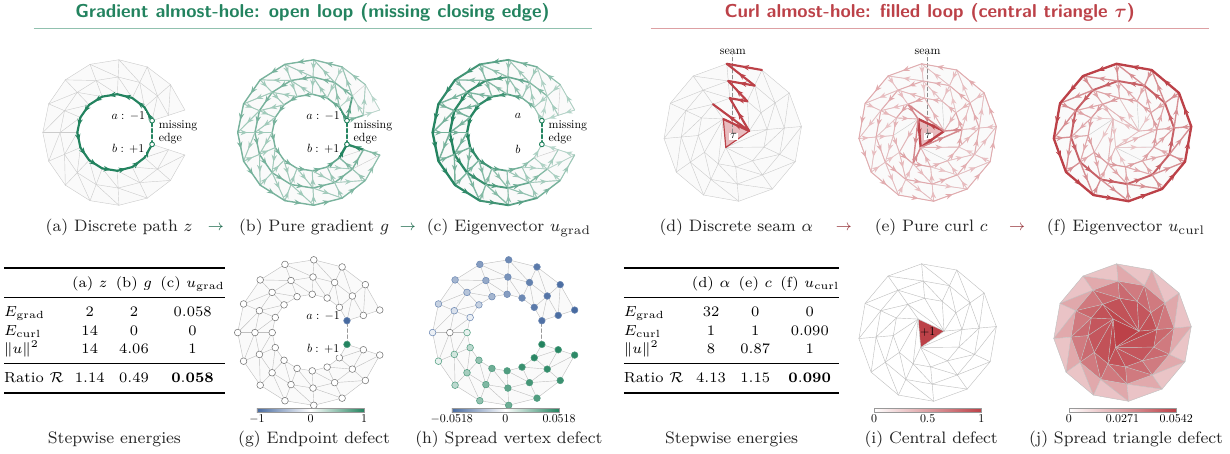}
    \caption{
        \textbf{Two distinct types of \enquote{almost-holes} arise on complexes with no true holes ($\beta_1 = 0$), depending on whether a loop is \enquote{not closed yet} or \enquote{already filled in}, and can be relaxed in three steps to the smallest gradient and curl eigenvectors of $L_1$.}
        \emph{Left (gradient):} A triangulated ring lacks a single closing edge between $a$ and $b$; adding that edge would close a hole and make the unit flow $z$ (a) a \emph{homology} generator in TDA.
        Without the closing edge, $z$ leaves net in/out-flow only at the open ends $a, b$ while inadvertently creating nonzero circulation on bordering triangles.
        Projecting $z$ onto the gradient space ($\operatorname{Im} B_1^\top$) yields $g$ (b), which removes all triangle circulation by routing flow along parallel paths around the ring while keeping the net vertex imbalance $B_1 g$ strictly at $a$ and $b$ (g).
        Minimising the Rayleigh quotient $\mathcal{R}(u)$ (defect energy per unit-norm flow) over gradient flows then relaxes this sharp source--sink pair into the eigenvector $u_{\mathrm{grad}}$ (c), whose small net flows enter and leave gradually along the ring (h), so that $\lambda_1^{\mathrm{g}}$ shrinks as the open loop or bridge grows longer.
        In real data, the end points of the \emph{missing edge} are not required to be geometrically close, and thus the gradient eigenvector can highlight long-range bridges as \enquote{straightened almost-closed loops}.
        \emph{Right (curl):} A single central triangle $\tau$ fills the hole of an annulus.
        Assigning $\pm 1$ flow $\alpha$ to edges crossing the dashed seam from $\tau$ to the outer rim (d) acts like a turnstile that counts net crossings of any loop.
        Without $\tau$, $\alpha$ would be a \emph{cohomology} generator in TDA.
        Every outer triangle crosses the seam once in and once out so its edge flows cancel, leaving $+1$ circulation alone on $\tau$.
        Projecting $\alpha$ onto the curl space ($\operatorname{Im} B_2$) restores vertex flow balance without changing any triangle circulation, turning $\alpha$ into a vortex $c$ around the disk (e) whose curl $B_2^\top c$ remains $+1$ on $\tau$ and $0$ everywhere else (i).
        Minimising $\mathcal{R}(u)$ over curl flows relaxes this single-triangle defect into $u_{\mathrm{curl}}$ (f), sharing small circulations smoothly across all triangles of the disk (j) so that $\lambda_1^{\mathrm{c}}$ shrinks as the filled sheet grows wider.
    }
    \label{fig:hodge-defects}
\end{figure*}

The signed vertex--edge incidence matrix $B_1$ of size $|V| \times |E|$, with entries in $\{-1, 0, 1\}$, maps an edge flow $u$ to the net flow $B_1 u$ arriving at each vertex, while its transpose $(B_1^\top f)(e) = f(j) - f(i)$ takes potential differences along each oriented edge $e = (i,j)$.
Likewise, the $|E| \times |F|$ edge--triangle incidence matrix $B_2$ maps triangle signals $\psi$ to weighted sums $B_2\psi$ of oriented triangle boundaries, while $(B_2^\top u)(\tau)$ gives the signed sum of the edge flow $u$ around $\tau \in F$.
At each vertex of an oriented triangle boundary, the incoming and outgoing edges contribute $+1$ and $-1$ to the net flow.
Thus $B_1$ maps each column of $B_2$ to zero, giving $B_1 B_2 = 0$ (and hence $B_2^\top B_1^\top = 0$).
Combining the down- and up-Laplacians $L_1^{\mathrm{down}} = B_1^\top B_1$ and $L_1^{\mathrm{up}} = B_2 B_2^\top$, which couple edges via shared vertices and triangles, we define the unweighted Hodge $1$-Laplacian on edge flows
\begin{equation}
    L_1 = B_1^\top B_1 + B_2 B_2^\top = L_1^{\mathrm{down}} + L_1^{\mathrm{up}}.
    \label{eq:hodge_laplacian}
\end{equation}
Since $B_1 B_2 = 0$, gradient flows in $\operatorname{Im} B_1^\top$ and curl flows in $\operatorname{Im} B_2$ are orthogonal, decomposing the edge-flow space into three $L_1$-invariant subspaces~\cite{lim2020hodge,schaub2021signal}:
\begin{equation}
    \mathbb{R}^{|E|} = \underbrace{\operatorname{Im} B_1^\top}_{\text{gradient}} \oplus \underbrace{\ker L_1}_{\text{harmonic}} \oplus \underbrace{\operatorname{Im} B_2}_{\text{curl}}.
    \label{eq:hodge_decomposition}
\end{equation}
From $u^\top L_1 u = \lVert B_1 u \rVert^2 + \lVert B_2^\top u \rVert^2$, harmonic flows ($h \in \ker L_1$) satisfy $B_1 h = 0$ and $B_2^\top h = 0$, so $\beta_1 = \dim \ker L_1$ counts independent $1$-dimensional holes.
Because $L_1$ acts as $L_1^{\mathrm{down}}$ on $\operatorname{Im} B_1^\top$ and as $L_1^{\mathrm{up}}$ on $\operatorname{Im} B_2$, it admits an orthonormal eigenbasis split into $\beta_1$ harmonic ($\lambda_i^{\mathrm{h}} = 0$), gradient ($0 < \lambda_1^{\mathrm{g}} \le \lambda_2^{\mathrm{g}} \le \cdots$), and curl ($0 < \lambda_1^{\mathrm{c}} \le \lambda_2^{\mathrm{c}} \le \cdots$) eigenvectors~\cite{grande2024disentangling}.
To see how gradient and curl eigenvectors relax two distinct notions of \enquote{almost-holes}, we start with the graph Laplacian.

\subheading{Graph Cuts, Dirichlet Energy, and Spectral Relaxation}
On the underlying graph $G = (V, E)$, the graph Laplacian $L_0 = B_1 B_1^\top$ measures the local variation of a vertex signal $f \in \mathbb{R}^{|V|}$ via $f^\top L_0 f = \sum_{\{i,j\}\in E} (f(j) - f(i))^2$, so its $0$-eigenspace encodes the connected components of $G$.
If a connected graph instead has two communities $A$ and $V \setminus A$, the mean-centred indicator $f$, $f(i) = \mathbf{1}_A(i) - |A|/|V|$, changes only along edges between them.
Its Rayleigh quotient $f^\top L_0 f / \lVert f \rVert^2$ equals the ratio cut~\cite{vonluxburg2007tutorial} and is small when few edges cross the cut relative to the community sizes.
Spectral clustering relaxes this discrete cut by minimising the Rayleigh quotient over all nonzero vectors orthogonal to $\ker L_0$ instead of only centred indicators. This yields the Fiedler vector, whose entries vary gradually inside dense clusters and jump steeply across the cut.
Small eigenvectors of $L_0$ can thus be viewed as relaxed indicator vectors of \enquote{almost} disconnected components.

\subheading{Gradient and Curl Eigenvectors as Relaxed Almost-Holes}
Harmonic flows ($u \in \ker L_1$), the edge analogue of disconnected components, circulate around holes by satisfying $B_1 u = 0$ and $B_2^\top u = 0$ simultaneously (\cref{fig:holey-chair-eigenvectors}).
A nonzero edge flow $u \in \mathbb{R}^{|E|}$ can therefore fail to be harmonic in two orthogonal ways, measured by its \emph{gradient energy}, \emph{curl energy}, and \emph{Hodge Rayleigh quotient}~\cite{schaub2021signal}:
\begin{gather}
    E_{\mathrm{grad}}(u) = \lVert B_1 u \rVert^2, \qquad
    E_{\mathrm{curl}}(u) = \lVert B_2^\top u \rVert^2, \nonumber\\
    \mathcal{R}(u) = \frac{u^\top L_1 u}{\lVert u \rVert^2} = \frac{E_{\mathrm{grad}}(u) + E_{\mathrm{curl}}(u)}{\lVert u \rVert^2}.
    \label{eq:hodge_rayleigh}
\end{gather}
Minimising $\mathcal{R}(u)$ over $\operatorname{Im} B_1^\top$ ($E_{\mathrm{curl}} = 0$) relaxes the first condition, so small gradient eigenvectors highlight open loops and thin bridges by spreading tiny net imbalances along chains of edges.
Minimising $\mathcal{R}(u)$ over $\operatorname{Im} B_2$ ($E_{\mathrm{grad}} = 0$) relaxes the second, so small curl eigenvectors highlight filled loops and $2$-dimensional sheets by spreading tiny circulations across triangulated patches.
\cref{fig:hodge-defects} and its caption explain both relaxations step by step from discrete edge defects to the smallest eigenvectors of $L_1$.

\begin{figure*}[!t]
    \centering
    \includegraphics[width=0.9\textwidth]{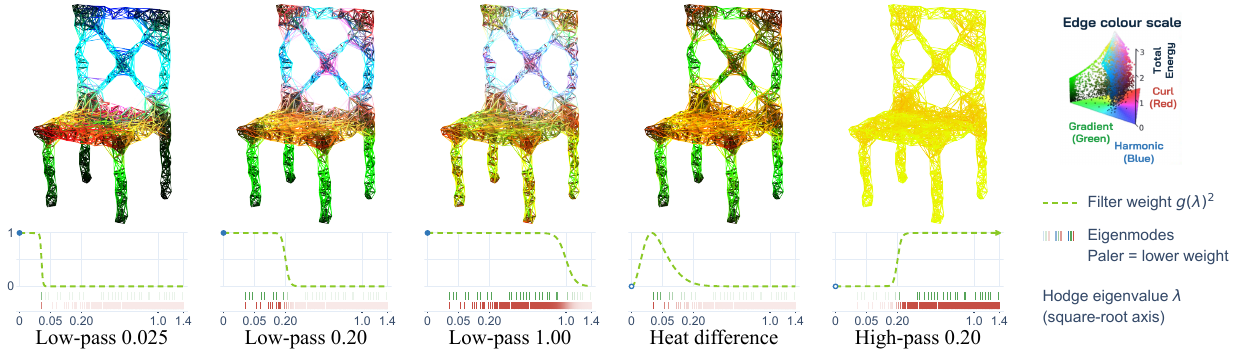}
    \caption{\textbf{Hodge edge energies across spectral filters.}
    For each filter, an edge's blue (harmonic), green (gradient), and red (curl) intensities reflect its share of each component's total energy across all edges.
    \emph{From left to right:} A low-pass Butterworth filter with \emph{very small cutoff} $\lambda_c=0.025$ retains only large-scale structures, including the four holes (blue), parts of the long legs (green), and the seat (red).
    \emph{Increasing the filter cutoff} to $\lambda_c=0.2$ changes the picture slightly: the legs are more uniformly high-gradient, whereas the clustered parts of the backrest increase in curl energy.
    A \emph{very high cutoff} $\lambda_c=1.0$ retains almost all eigenvectors, so the signal degrades and most edges are split between gradient and curl energy.
    Using a \emph{heat difference kernel} $g(\lambda)^2 \propto e^{-\lambda/0.06} - e^{-\lambda/0.01}$ removes the harmonic contribution at $\lambda=0$ and divides the backrest between gradient (straight parts) and curl (intersections) energy.
    In the rightmost plot, we see that the \emph{high-pass filter} does not reveal a meaningful signal.
    }
    \label{fig:holey-chair-filter-sweep}
\end{figure*}

\section{Multiscale Hodge Energy Signatures}
\label{sec:signatures}
In \cref{sec:understanding_hodge}, we discussed geometric and topological structures highlighted by the smallest harmonic, gradient, and curl eigenvectors.
Individual eigenvectors, however, are fragile as local descriptors: their entries flip sign when edge orientations are reversed, and whenever eigenvalues repeat (such as $\lambda_1^{\mathrm{h}}$--$\lambda_4^{\mathrm{h}} = 0$ in \cref{fig:holey-chair-eigenvectors}) or cluster closely, rotating the basis within that eigenspace changes individual edge entries.
Moreover, $E_{\mathrm{grad}}(u)$ in~\eqref{eq:hodge_rayleigh} sums imbalances at vertices whereas $E_{\mathrm{curl}}(u)$ sums circulations on triangles, so gradient and curl eigenvalues live on different numerical scales and must be filtered separately~\cite{grande2024disentangling}.
Pooling squared eigenvector entries through smooth, subspace-specific filters removes sign and basis ambiguities while sweeping from coarse to fine spatial scales on a single complex.
Finally, because any single complex contains only the loops and triangles present at one connection threshold, evaluating these filtered energies across a growing filtration $(K_\varepsilon)$ tracks structures as gaps close into loops and dense regions fill with triangles.

\begin{definition}[Multiscale Localised Hodge Energy Signature]
\label{def:signature}
Let $(K_\varepsilon)_{\varepsilon > 0}$ be a filtration of finite simplicial complexes $K_{\varepsilon_0} \subseteq K_{\varepsilon_1} \subseteq \cdots$ ($\varepsilon_0 < \varepsilon_1 < \cdots$) on a shared vertex set $V$.
At scale $\varepsilon$, let $\{(\lambda_{i,\varepsilon}, u_{i,\varepsilon})\}_{i=1}^{|E_\varepsilon|}$ be an orthonormal eigenbasis of $L_{1,\varepsilon} = B_{1,\varepsilon}^\top B_{1,\varepsilon} + B_{2,\varepsilon} B_{2,\varepsilon}^\top$, partitioned into index sets $\mathcal{I}_{T,\varepsilon}$ for $T \in \{\text{harmonic}, \text{gradient}, \text{curl}\}$.
For a spectral filter $g \colon [0, \infty) \to \mathbb{R}$, the \emph{localised Hodge energy} of an edge $e \in E_\varepsilon$ and the pooled \emph{node signature} at $v \in V$ are
\begin{align}
    E_{T,\varepsilon}^g(e) &= \sum_{i \in \mathcal{I}_{T,\varepsilon}} g(\lambda_{i,\varepsilon})^2 u_{i,\varepsilon}(e)^2, \label{eq:hodge_energy}\\
    s_{T,\varepsilon}^g(v) &= \operatorname{Agg}_{e \ni v} E_{T,\varepsilon}^g(e), \label{eq:node_signature}
\end{align}
where $\operatorname{Agg}$ summarises incident edge energies (e.g., mean or maximum).
Collecting $s_{T,\varepsilon}^g(v)$ across components $T$, filtration scales $\varepsilon$, and a bank of filters $g$ defines the multiscale signature of $v$.
\end{definition}
The energy $E_{T,\varepsilon}^g(e)$ places a unit flow on edge $e$, projects it onto subspace $T$, and measures how much energy remains after weighting each eigenvector by $g(\lambda_{i,\varepsilon})$ (\cref{fig:fig1}, right).
Squaring $u_{i,\varepsilon}(e)$ removes the dependence on edge orientations, and summing over $i \in \mathcal{I}_{T,\varepsilon}$ makes $E_{T,\varepsilon}^g(e)$ invariant to orthogonal rotations inside repeated eigenspaces and stable when nearby eigenvalues cluster or swap order.
In particular, since all harmonic modes have $\lambda = 0$, any filter with $g(0) = 1$ records the squared norm of the harmonic projection of a unit flow on $e$.
Choosing different filter shapes $g$ probes different spatial scales on $K_\varepsilon$, as detailed in \cref{fig:holey-chair-filter-sweep}: low-pass filters (e.g., the order-$n$ Butterworth filter $g_c(\lambda) = (1 + (\lambda / \lambda_c)^{2n})^{-1/2}$ with cutoff $\lambda_c$) isolate large-scale loops, bridges, and sheets; band-pass filters (e.g., heat-kernel differences) drop the $\lambda = 0$ harmonic modes to isolate intermediate structure; and high-frequency modes largely reflect local meshing noise.
We can extend \cref{def:signature} directly to weighted Hodge Laplacians~\cite{lim2020hodge,schaub2020random,hoppe2025cell} and to general $k$-simplices $\sigma \in K_\varepsilon$ via $L_{k,\varepsilon} = B_{k,\varepsilon}^\top B_{k,\varepsilon} + B_{k+1,\varepsilon} B_{k+1,\varepsilon}^\top$.

\section{Experiments}
We evaluate our signatures on two segmentation benchmarks as a sanity check, without aiming for state-of-the-art scores.
We feed them to PointNet~\cite{qi2017pointnet}, which processes 3D coordinates pointwise without a built-in local graph, to test whether they carry geometric and topological information that a neural network can exploit.

\subheading{Setup}
Using \cref{def:signature} as point-level features for 3D shape segmentation, we build 2D $\alpha$-complexes at three increasing connection scales with the unnormalised Hodge $1$-Laplacian, capturing both fine local loops (before they fill in) and coarser bridges and surface sheets.
Since eigenvalues shift as complexes grow denser, we keep filter scales comparable by placing the cutoffs $\lambda_c$ of four eighth-order ($n = 8$) Butterworth low-pass filters at the $4$th, $8$th, $16$th, and $32$nd positive eigenvalues of each $K_\varepsilon$.
At each point $v$, we summarise incident-edge energies (via means, maxima, and relative subspace shares) and contrast them with those on the opposite edges of triangles meeting at $v$, which helps separate points on loop rims, thin bridges, or creases from points inside uniform sheets.

\begin{table}[t]
    \centering
    \caption{PointNet segmentation with and without localised Hodge energy descriptors: mean instance mIoU over three seeds.}
    \label{tab:pointnet_hodge}
    \begin{scriptsize}
    \setlength{\tabcolsep}{3.5pt}
    \begin{tabular}{llccc}
        \hline
        Data & Train set & XYZ & +Hodge & $\Delta$ \\
        \hline
        Synthetic & 16 scenes & 0.223 & 0.286 & +0.064 \\
        Synthetic & 64 scenes & 0.414 & 0.551 & +0.137 \\
        Synthetic & 512 scenes & 0.689 & 0.751 & +0.062 \\
        ShapeNetPart & 2/class & 0.542 & 0.577 & +0.035 \\
        ShapeNetPart & 5/class & 0.594 & 0.616 & +0.023 \\
        ShapeNetPart & all & 0.821 & 0.829 & +0.008 \\
        \hline
    \end{tabular}
    \end{scriptsize}
\end{table}

\subheading{Segmentation Benchmarks}
We first benchmark these features with a PointNet segmentation architecture on synthetic 256-point scenes drawn from six geometric templates, with six structural point labels.
The baseline sees only 3D coordinates, while the Hodge variant adds a compact 36-dimensional point summary across the three scales.
Across three random seeds and training set sizes from 16 to 512 scenes, Hodge descriptors improve instance mIoU at every size, with a peak gain of $+0.137$ at 64 training scenes (\cref{tab:pointnet_hodge}).

We then test the full multiscale signature on the ShapeNetPart part-segmentation benchmark~\cite{yi2016scalable} using 512 points per shape over three random seeds.
Hodge features improve PointNet performance across all budgets, with the largest gains when labelled shapes are scarce: instance mIoU increases by $+0.035$ at 2 samples per class and $+0.023$ at 5 samples per class, tapering at larger budgets while remaining positive on the full dataset (\cref{tab:pointnet_hodge}).
In control runs on ShapeNetPart, replacing the signatures with matched Gaussian noise, shuffling them across shapes or points, or keeping only local edge counts removes the gain or hurts performance.
This indicates that PointNet exploits the local Hodge structure at each point rather than merely extra input channels or local edge density.

\section{Discussion}

The proposed signatures are best viewed as localised Hodge-spectral measurements across scale.
They inherit the signal-processing interpretation of spectral filters, the higher-order framework of the Hodge decomposition, and the practical interpretability of pointwise signatures.
The experiments indicate that the resulting signatures provide localised, quantifiable descriptors that are sensitive to geometric and topological structure across scales and exploitable by a neural network for downstream tasks.

\subheading{AI Notice}
The authors used Claude Opus, ChatGPT Sol, and Gemini Carbon to assist in writing and editing the manuscript and the code.
All authors reviewed the final manuscript and take full responsibility for the content.
\bibliographystyle{IEEEtran}
\bibliography{HGCPlusReferences}

\end{document}